\documentclass[aip,rsi,reprint,superscriptaddress,amsmath,amssymb]{revtex4-1}

\usepackage{graphicx}
\usepackage{bm}
\usepackage[utf8]{inputenc}
\usepackage[T1]{fontenc}
\usepackage{mathptmx}
\usepackage{etoolbox}

\makeatletter
\def\@email#1#2{%
  \endgroup
  \patchcmd{\titleblock@produce}
    {\frontmatter@RRAPformat}
    {\frontmatter@RRAPformat{\produce@RRAP{*#1\href{mailto:#2}{#2}}}\frontmatter@RRAPformat}
    {}{}
}%
\makeatother

\newcommand{\sups}{\textsuperscript}
\newcommand{\subs}{\textsubscript}
\begin{document}

\title{A proton spectrometer for high-repetition-rate inertial fusion energy experiments}

% Author order and affiliation text preserved from your uploaded main.tex.
% Identical affiliations are automatically grouped by REVTeX.
\author{S. B. Reeve}
% Uncomment and fill in for the actual corresponding author:
% \email{corresponding.author@institution.edu}
\affiliation{Massachusetts Institute of Technology, Cambridge, Massachusetts 02139, USA}

\author{X. Vaisseau}
\affiliation{Focused Energy Inc., Redwood City, 94063 CA, USA; Focused Energy GmbH, Darmstadt, 64293, Germany}

\author{N. R. Schwartz}
\affiliation{Massachusetts Institute of Technology, Cambridge, Massachusetts 02139, USA}
\author{C. W. Wink}
\affiliation{Massachusetts Institute of Technology, Cambridge, Massachusetts 02139, USA}
\author{T. E. Evans}
\affiliation{Massachusetts Institute of Technology, Cambridge, Massachusetts 02139, USA}
\author{S. G. Dannhoff}
\affiliation{Massachusetts Institute of Technology, Cambridge, Massachusetts 02139, USA}

% \author{D. Callahan}
% \affiliation{Focused Energy Inc., Redwood City, 94063 CA, USA; Focused Energy GmbH, Darmstadt, 64293, Germany}
% \author{W. Theobald}
% \affiliation{Focused Energy Inc., Redwood City, 94063 CA, USA; Focused Energy GmbH, Darmstadt, 64293, Germany}

\author{M. Gatu Johnson}
\affiliation{Massachusetts Institute of Technology, Cambridge, Massachusetts 02139, USA}
\author{J. A. Frenje}
\affiliation{Massachusetts Institute of Technology, Cambridge, Massachusetts 02139, USA}

\date{\today}

% REVTeX requires the abstract BEFORE \maketitle.
% abstract.tex should contain \begin{abstract} ... \end{abstract}.
% If your file contains plain text only, wrap this entire conditional in
% an abstract environment and remove that environment from the example file.
% \IfFileExists{abstract.tex}{%
%   \input{abstract}%
% }{%
%   \input{examples/abstract_example}%
% }
\begin{abstract}
A conceptual design of an active proton spectrometer intended for high-repetition-rate inertial fusion energy experiments is presented. The design builds on the Wedge Range Filter spectrometer by replacing the passive CR-39 detector with a segmented semiconductor detector positioned behind an aluminium wedge. The energy-dependent proton transmission through the varying wedge thickness produces a spatial distribution of integrated strip signals from which the incident spectrum can be reconstructed. The concept was evaluated using SRIM energy-loss calculations and Geant4 simulations, and considerations of detector geometry, spectral unfolding, and background response are discussed. Representative primary and secondary D\sups{3}He proton energy distributions were successfully reconstructed, including their principal spectral features and peak positions, supporting the feasibility of an electronically read out proton spectrometer for high-repetition-rate applications.

\end{abstract}
\maketitle

% Your private manuscript stays in your Overleaf project.
% The example is used only while text_v4.tex is absent.
% \IfFileExists{text_v4.tex}{%
%   \input{text_v4}%
% }{%
%   \input{examples/body_example}%
% }
\section{Introduction}

Charged-particle spectrometry is an important diagnostic for inertial confinement fusion (ICF), providing information on both the fusion products and the properties of the compressed fuel. In particular, proton spectroscopy can be used to characterise the fuel areal density ($\rho R$) and its spatial asymmetry through measurements of primary or secondary D\sups{3}He proton spectra \cite{Seguin2002, Seguin2003, Seguin2012, Frenje2020}. The compact Wedge Range Filter (WRF) spectrometer is routinely used for this purpose at facilities including OMEGA and the National Ignition Facility \cite{Seguin2012, Zylstra2012}. The spectrometer comprises an aluminium wedge positioned on top of a passive CR-39 detector. However, the use of such passive detectors requires post-shot processing, which limits the spectrometers suitability for the high-repetition shot rates anticipated for future inertial fusion energy (IFE) facilities. The development of active charged-particle diagnostics capable of operating in the high-flux environment of ICF and IFE experiments is therefore of great interest for rapid and potentially automated measurements.

In this article, a new concept of an active-detector proton spectrometer is described, for the intent to measure energy distributions of D\sups{3}He protons produced by primary or secondary reactions. The concept is to have an aluminium wedge positioned in front of a segmented semiconductor detector. The detector would operate in integrated-current mode to avoid the severe experimental demands of individual-particle timing in ICF experiments. The energy distribution is then reconstructed based on the set of integrated signals. Most notably, the electronic readout obviates post-shot processing and is inherently compatible with high repetition rates. Section~\ref{conc_des} introduces the spectrometer concept and assesses its feasibility using deterministic energy-loss calculations. Section~\ref{simulation} describes the Monte Carlo model used to simulate the detector response. Section~\ref{spec_rec} presents the methods used to reconstruct the incident proton spectra. Section~\ref{performance} evaluates the simulated spectrometer performance and the stability and accuracy of the reconstruction. Section~\ref{ife_envi} considers the semiconductor operation, radiation backgrounds and other practical requirements for implementation in an IFE environment.

\section{Conceptual description}
\label{conc_des}

\begin{figure}
    \centering
    \includegraphics[width=0.36\textwidth]{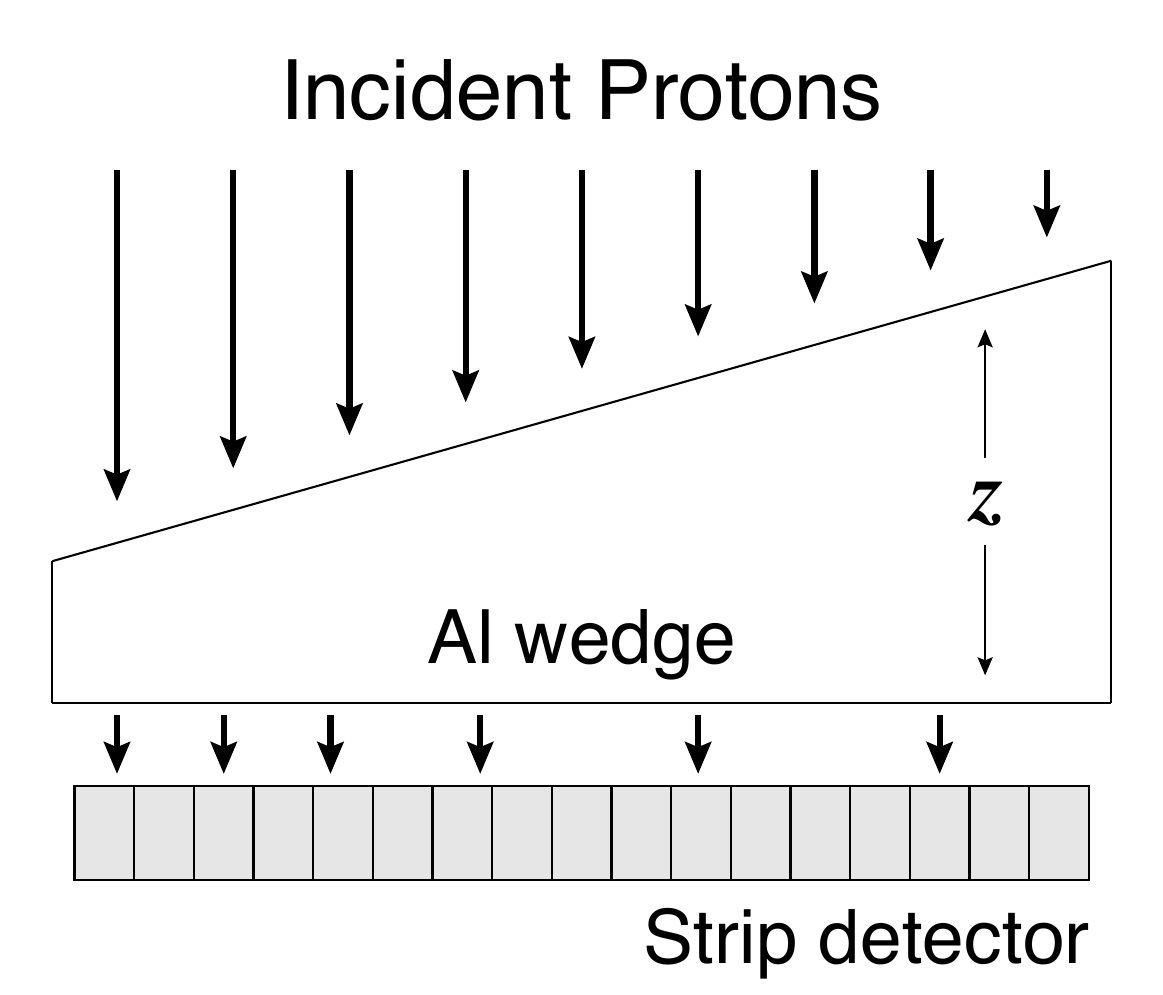}
    \caption{Scheme of the proposed proton spectrometer. The aluminium wedge has dimensions of $\sim$2.4~cm~$\times$~2.4~cm with the thickness ranging from $\sim$400~$\mu$m to $\sim$2.0~mm. The segmented strip detector is positioned behind with wedge with strip pitches ranging $\sim$0.5--1.0 mm.}
    \label{scheme}
\end{figure}

The spectrometer, as illustrated in Figure~\ref{scheme}, utilises a compact aluminium wedge, which has lateral dimensions of 2.4~cm~$\times$~2.4~cm and a thickness varying from 440~$\mu$m to 1.8~mm. A segmented strip detector is positioned directly behind the wedge, with each strip preceded by a different thickness. Strip pitches in the range $\sim$0.5--1.0~mm are considered, representative of commercially available silicon strip detectors \cite{micron} (the choice of pitch is examined further in Section~\ref{simulation}).

The proton emission from an ICF or IFE implosion occurs on a timescale of the order of a nanosecond \cite{Seguin2003}. Under these conditions, individual protons are challenging to resolve with conventional readouts. The detector is therefore operated in an integrated-current mode, with each strip measuring the total charge generated over the duration of the proton emission. The charge collected by a single strip is governed by the energy-loss characteristics of the protons after traversing the corresponding wedge thickness. The set of integrated strip signals then contains information about the incident proton energy distribution, which can be recovered by solving the associated inverse problem. The total energy deposited in strip $i$ may be expressed as
\begin{equation}
    E_i=\int \frac{\mathrm{d}N}{\mathrm{d}E}
    \left\langle E_{\mathrm{dep},i}(E)\right\rangle
    ,\mathrm{d}E,
\end{equation}
where $\mathrm{d}N/\mathrm{d}E$ is the energy distribution of the protons incident over the wedge aperture and $E_{\mathrm{dep},i}(E)$ is the energy deposited in the active region of strip $i$. The brackets denote the mean response, including energy-loss fluctuations, scattering, secondary-particle transport and possible proton punch-through. For silicon, the corresponding collected charge is $Q_i=(e/\varepsilon_{\mathrm{Si}})E_i$, assuming complete charge collection, where $\varepsilon_{\mathrm{Si}}\simeq3.6$ eV. The problem may be discretised and written in matrix form,
\begin{equation}
    Q_i=\sum_j R_{ij}N_j,
    \label{caf}
\end{equation}
where $N_j$ is the number of incident protons in energy bin $j$, and $R_{ij}$ is the mean energy deposited in strip $i$ per proton in that energy bin. The response matrix R encapsulates the effects of energy loss and transmission, as well as finite detector resolution and detection inefficiencies. Once a response matrix has been determined (either through simulation or appropriate control samples), the incident proton energy spectrum may be reconstructed from Equation~\ref{caf} using regularised unfolding techniques.

\subsection{Evaluation}
\label{evaluation}

\begin{figure}
    \centering
    \includegraphics[width=0.42\textwidth]{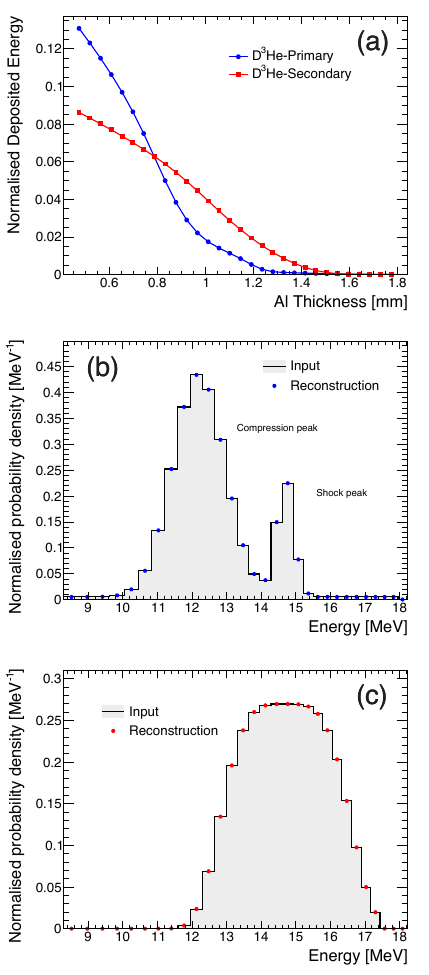}
    \caption{(a) Normalised detector profiles calculated using SRIM for the synthetic primary (circles) and secondary (squares) D\sups{3}He proton distributions, using a detector strip pitch of 800~$\mu$m. Each profile is divided by the total energy deposited across the detector strips. The input spectra (shaded) and RL reconstructions (markers) are shown for (b) the primary and (c) secondary cases. Both spectra are shown as probability densities normalised to unit area.}
    \label{cal_plots}
\end{figure}

A deterministic energy-loss model was first used to assess the concept. The wedge was divided into segments with  pitches in the range of 0.5--1.0~mm and proton energy loss and transmission through each segment were calculated using SRIM \cite{Ziegler2010} (scattering and detector effects were omitted). Synthetic D\sups{3}He proton energy distributions were used as inputs, chosen to represent the primary and secondary spectra typically measured by a WRF spectrometer from D\sups{3}He and D\subs{2} gas-filled implosions, respectively. Examples of such measurements are given in Reference~\cite{RyggThesis2006}. The primary D\sups{3}He spectrum contains a distinct shock-burn component and a downshifted compression-burn component and was modelled using two Gaussian distributions. The secondary spectrum is broad and flat, reflecting the kinematic distribution of the energetic \sups{3}He reactants and was  modelled with a super-Gaussian distribution. For each proton energy in the distribution, the transmission probability and subsequent residual energy were determined for each segment weighted by the thickness across the segment. The residual energies were summed to obtain a total energy for each strip and combined to produce an energy profile. This represents the expected integrated signal profile should a measurement of the transmitted proton energy be made by a segmented detector placed behind the wedge. Figure~\ref{cal_plots}(a) shows the calculated detector profiles, for a strip pitch of 0.8~mm (the choice pitch is further examined in Section \ref{performance}), resulting from the primary and secondary proton distributions. The profiles are normalised to unit summed deposited energy.

A response matrix was constructed using the same deterministic calculations for a sequence of monoenergetic proton beams spanning the detector energy range. The energy-bin boundaries were set by the breakthrough energies at the thin and thick boundaries of each wedge segment. The representative energy of each bin was the average breakthrough energy weighted by the thickness across the segment. The matrix elements describe the expected integrated signal in a given strip from protons within a particular incident-energy bin. The calculated profiles were unfolded using the response matrix, which is further detailed in Section~\ref{spec_rec}.

The reconstructed distributions for the deterministic model are compared with the input distributions in Figures~\ref{cal_plots}(b) and \ref{cal_plots}(c). The input and reconstructed distributions were independently normalised to unit area to allow comparison of the recovered spectral shape. The reconstructions reproduce both the peaked primary spectrum and the broad secondary spectrum, including the positions of the primary shock- and compression-burn components. This demonstrates that the energy-loss pattern produced across the wedge retains sufficient information to recover representative incident proton spectra. A downshift of the incident spectrum should therefore be measurable, allowing the burn-averaged areal density, $\rho R$, to be inferred from the proton energy loss through the fuel \cite{Rygg2006,Seguin2003,Zylstra2012}. Measurements with spectrometers along multiple lines of sight could then be used to investigate angular variations in $\rho R$ and implosion asymmetry \cite{Seguin2002}.

\subsection{Geometrical considerations}

The achievable energy resolution of the spectrometer is determined by the relationship between the wedge geometry and the detector segmentation. In principle, finer detector segmentation provides narrower energy intervals and therefore higher spectral resolution. However, the strip pitch cannot be reduced indefinitely. Multiple Coulomb scattering in the aluminium produces a lateral spread of the transmitted protons. Reducing the pitch increases the fraction of events where energy is deposited across adjacent strips. Correlations between the strip signals become increased and therefore the stability of the unfolding is reduced.

The wedge thickness is constrained by the required energy acceptance and the stopping power of the detector. Protons fully stopping within the active detector simplifies the response, although the additional structure introduced by proton punch-through may be represented in the response matrix. For conventional reverse-biased silicon diode detectors, depletion depths are limited to 1--2~mm \cite{Knoll2010} (for example, Micron Semiconductor Ltd. offers devices up to 1.5~mm in thickness \cite{micron}). An energy range of 8–18~MeV is sufficient to sample both primary and secondary distributions and any downshifts. SRIM stopping power calculations show that, for a  1.5~mm silicon detector and an acceptance up to $\sim$18~MeV, a minimum aluminium thickness of approximately 400~$\mu$m is required for proton containment. Yet, such a thickness raises the minimum energy acceptance to $\sim$8.5~MeV. Additionally, the maximum wedge thickness need only be sufficient to stop protons at the upper limit of the required energy range. The thickness of aluminium sufficient to stop 18~MeV protons is approximately 1.8~mm; more material would provide no further spectral information.\par 

Within these constraints, the wedge dimensions can be varied to optimise the spectral resolution. For a fixed strip pitch, a wedge with a large thickness gradient samples a larger energy interval between adjacent strips, reducing the number of strips across a given energy range and consequently increasing the effective energy-bin width. Conversely, a longer or more gradually varying wedge provides a greater number of strips over the same energy interval and therefore finer energy sampling. Increasing the number of energy bins, however, does not necessarily improve the reconstructed resolution due to the increased sensitivity to statistical fluctuations. The selected geometry is therefore a compromise between the intrinsic spatial resolution of the detector, proton transport through the spectrometer, the required energy acceptance, and the stability of the spectral reconstruction. Different detector technologies and energy ranges may favour different wedge dimensions.

\section{Simulation}
\label{simulation}

Monte Carlo simulations were performed with Geant4 \cite{Agostinelli2003} to assess the transport properties and achievable resolutions of the proposed spectrometer. The model employed an 2.4~cm~$\times$~2.4~cm aluminium  wedge with a thickness varying from 440~$\mu$m to 1800~~$\mu$m, and a silicon strip detector, with a thickness of 1.5~mm, positioned immediately behind the wedge. The detector area was chosen such that it was fully covered by the wedge. In experiments, the spectrometer will be positioned at large distances from the target. Therefore, a spatially uniform, parallel proton beam distributed across the full wedge aperture was assumed for the proton flux incident on the spectrometer. Geant4 treats particle transport on an event-by-event basis. The energy deposited in each strip was accumulated over all simulated proton histories to obtain the integrated strip signals corresponding to a single proton burst, producing the measured detector energy profile.

\section{Spectral Reconstruction}
\label{spec_rec}

The inversion of Equation~\ref{caf} constitutes an ill-posed inverse problem, in which small fluctuations in the detector profile can produce large variations in the reconstructed spectrum. There exist many regularisation techniques for stable unfolding. One such technique is singular value decomposition (SVD), which suppresses poorly constrained components associated with small singular values through truncation or filtering \cite{Hoecker1996}. In the present study, SVD-based approaches, including direct regularisation of the singular values, reproduced the input distributions from the deterministic calculated profiles. Yet, when applied to the simulated detector profiles the reconstructed spectra became increasingly sensitive to the choice of energy binning and regularisation. Iterative approaches provide an alternative means of regularisation. The Richardson--Lucy (RL) method is an iterative maximum-likelihood solution in which the reconstructed spectrum is successively updated according to the difference between the measured and predicted detector profiles \cite{Richardson1972,Lucy1974,Zech2013}. Related iterative Bayesian approaches have also been developed for detector unfolding, including the method of D'Agostini \cite{DAgostini1995}. Of the methods investigated here, the RL approach provided the most stable reconstruction of the simulated detector profiles, whilst the SVD-based methods required a substantially reduced number of energy bins and careful regularisation.

In the RL approach the number of iterations acts as the regularisation parameter: early stopping suppresses poorly constrained fluctuations, whereas continued iteration approaches the unregularised solution. The evolution of the chi-squared varies between independent simulated profiles, therefore, a single fixed stopping iteration is not suitable. Following the method proposed by in Reference \cite{Zech2013}, the p-value derived from the change in chi-squared was evaluated at each iteration. The crossing of a p-value of 0.5 was used to define a characteristic iteration for each profile, and three times this crossing iteration gave stable reconstructions for almost all simulated profiles. The author of Reference \cite{Zech2013}, however, highlights that unfolding is not an entirely objective procedure. The choice of regularisation requires informed judgement based on the stability and bias of the reconstructed spectra, and may vary for certain cases.

\section{Performance}
\label{performance}

\begin{figure}
    \centering
    \includegraphics[width=0.42\textwidth]{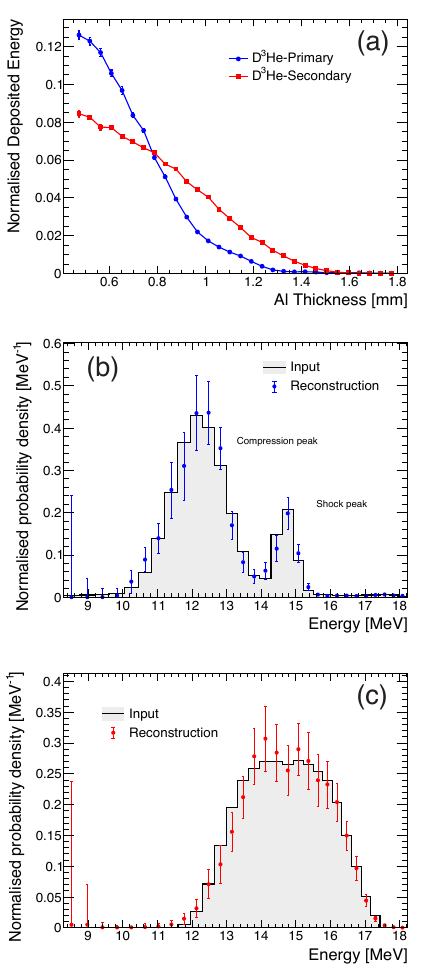}
    \caption{(a) Normalised detector profiles obtained from the Geant4 simulations of the synthetic (circles) and secondary (squares) D\sups{3}He proton distributions. Each profile is divided by the total energy deposited across the detector strips. The input spectra (shaded) and RL reconstructions (markers) with propagated uncertainties are shown for (b) the primary and (c) secondary cases. Both spectra are shown as probability densities normalised to unit area.}
    \label{sim_plots}
\end{figure}

The simulated reconstruction was evaluated using synthetic primary and secondary D\sups{3}He distributions, each generated with $10^5$ incident protons. The input spectra and corresponding detector profiles are shown in Figure~\ref{sim_plots}(a). A response matrix was generated from a series of monoenergetic proton simulations using the energy bins described in Section~\ref{evaluation}. The reconstructed spectra are compared with the input distributions in Figures~\ref{sim_plots}(b) and \ref{sim_plots}(c). The RL unfolding recovers the shock- and compression-burn components of the primary spectrum and the broad shape of the secondary spectrum. However, the differences are more marked than for the deterministic calculation.

For the simulated detector profiles, statistical uncertainties were determined from the energy deposited by each proton in every detector strip, retaining the variation of each strip signal and correlations between strips. A compound-Poisson model described fluctuations in both the number of incident protons and the energy deposited by each proton, whilst the finite simulation statistics of the monoenergetic response functions were evaluated separately. The detector profile and response matrix were repeatedly varied according to the calculated uncertainties and correlations, and each variation was unfolded using the same regularisation. The spread of the reconstructed spectra gave the uncertainty and correlations between energy bins, with the independent contributions from the detector profile and response matrix combined. The uncertainties increase towards lower energies, where neighbouring energy bins produce less distinct detector responses and are consequently less well constrained. 

The reconstructed spectra from 50 independent simulations were fitted using the complete covariance between energy bins. A constant fit to the difference between the input and reconstructed parameters was used to determine any reconstruction biases, while the sample standard deviation described the variation between runs. The fitted biases and sample standard deviations are listed in Table~\ref{fit_paras}. The centroid biases did not exceed 45~keV, with sample standard deviations of 26--34~keV. The spectral widths were less accurately recovered, particularly for the broad secondary distribution, for which the fitted width was underestimated by approximately 319~keV. Overall, the the simulated detector response and reconstruction method retain the peak and centroid information needed to recover spectral positions to within tens of keV, supporting measurements of proton energy shifts.

\begin{table}
\centering
\caption{Biases in the fitted parameters of the reconstructed primary and secondary D\sups{3}He spectra obtained from 50 independent simulations. The bias is defined as the input value minus the reconstructed value, and SD denotes the sample standard deviation.}
\label{fit_paras}
\begin{ruledtabular}
\begin{tabular}{llcc}

Spectrum & Parameter & Bias [keV] & SD [keV] \\
\hline
Primary
& Compression-burn $\mu$ & 6(5) & 26 \\
& Compression-burn $\sigma$ & 23(10) & 57 \\
& Shock-burn $\mu$ & 45(6) & 34 \\
& Shock-burn $\sigma$ & $-93(7)$ & 48 \\
\hline
Secondary
& Centre & $-29(5)$ & 27 \\
& Width & 319(10) & 56 \\

\end{tabular}
\end{ruledtabular}
\end{table}

The number of incident protons required for stable reconstruction was examined using independent simulations containing $10^3$ to $10^7$ protons. The normalised root-mean-square deviation from the deterministic profile decreased with increasing proton number, beginning to plateau near $10^5$, with the reconstructed spectra becoming more consistent between independent runs. An incident proton number of $10^5$ was adopted as a practical lower bound for the present analysis, but should not be considered as a strict performance threshold for the spectrometer.

The detector performance was evaluated for a range of pitches between 0.4 and 1.2~mm by comparing the simulated and deterministic profiles and examining the reconstructed spectra. The closest agreement was obtained at 0.8~mm followed by 0.6~mm, with both pitches producing comparable reconstructions. However, the finer pitch provides narrower energy bins at the expense of increased correlations between adjacent strips. A pitch of 0.8~mm was therefore selected as the best overall compromise between spectral resolution and reconstruction stability.

\section{IFE environments}
\label{ife_envi}

Operation of the proposed semiconductor detector under the high instantaneous particle fluxes of an IFE experiment will require experimental characterisation. In silicon, approximately 3.6~eV of deposited energy is required to produce an electron--hole pair \cite{Knoll2010}. For incident proton numbers of order 10\sups{5} at MeV energies, the resulting ionisation can therefore generate a substantial integrated charge. The energy-to-charge response, linearity, dynamic range, and charge collection must therefore be established over the expected operating range. In practice, the spectrometer position and solid-angle acceptance will also need to be optimised to provide the fluence required for statistically stable reconstruction, whilst maintaining an appropriate signal-to-background ratio and avoiding saturation of the detector or readout electronics.

Background radiation and the electromagnetic environment provide additional practical considerations. The aluminium wedge suppresses charged particles with insufficient range \cite{Ziegler2010} and strongly attenuates lower-energy X-rays, to which silicon is particularly sensitive. More penetrating X-rays, $\gamma$ rays, neutrons, and relativistic electrons may still contribute to the integrated signal. However, the simulated neutron and $\gamma$-ray energy deposition was approximately two orders of magnitude below that from transmitted protons across the expected measured energy range. The relative background contribution will depend on the respective distributions and the position of the diagnostic and should therefore be established experimentally. EMP is also a recognised consideration for active diagnostics at high-energy laser facilities \cite{Bruhaug2022}, requiring appropriate shielding, grounding, and readout design.

Repeated operation required for IFE experiments will introduce cumulative radiation damage. Irradiation of silicon can increase the leakage current, modify the depletion voltage, and reduce the charge-collection efficiency as the accumulated fluence increases \cite{Moll2018}. For repetition rates, the detector response would need to be characterised as a function of accumulated fluence, as radiation-induced changes, for example, could introduce a drift in the energy-to-charge calibration. These considerations do not alter the underlying spectrometer concept, but represent practical considerations to be addressed during experimental validation.

\section{Conclusion}
\label{conclusion}

A conceptual design for an active development of the WRF proton spectrometer has been presented, replacing the conventional passive CR-39 detector with a segmented detector positioned behind an aluminium wedge. The position-dependent energy loss of protons through the wedge produces a charge profile across the detector strips, from which the incident proton energy distribution can be reconstructed. Simulations demonstrate that the measured detector profile contains sufficient information to reproduce the characteristic shape of representative proton energy distributions. The concept provides a basis for further development of a compact proton spectrometer suitable for high-repetition-rate IFE experiments.

% Remove this input if these sections already occur in text_v4.tex;
% otherwise complete the placeholders in backmatter.tex before submission.
% COMPLETE THESE PLACEHOLDERS BEFORE SUBMISSION.
% Do not duplicate sections already present in text_v4.tex.
% If applicable, place a Supplementary Material section after the conclusion,
% before acknowledgments. Describe only material you actually provide.

\begin{acknowledgments}
This work was supported by the INFUSE DOE SC FES Private/Public Partnership ProgDE-SC0026163ram contract number. 

\end{acknowledgments}

\section*{Author declarations}
\subsection*{Conflict of interest}
The authors have no conflicts to disclose.

% If the work involves human participants or animals, add an Ethics approval
% subsection with the actual approval and consent details, as applicable.

\subsection*{Author contributions}
\textbf{S. B. Reeve}: Conceptualization (equal); Data curation (lead); Formal analysis (lead); Investigation (lead); Methodology (lead); Software (lead); Validation (lead); Visualization (lead); Writing – original draft (lead); Writing – review \& editing (lead).
\textbf{X. Vaisseau}: Conceptualization (supporting); Funding acquisition (equal); Methodology (supporting); Project administration (equal).
\textbf{N. R. Schwartz}: Conceptualization (supporting); Methodology (supporting); Writing – review \& editing (supporting).
\textbf{C. W. Wink}: Conceptualization (supporting); Methodology (supporting); Writing – review \& editing (supporting).
\textbf{T. E. Evans}: Methodology (supporting).
\textbf{S. G. Dannhoff}: Methodology (supporting).
\textbf{M. Gatu Johnson}: Methodology (supporting); Writing – review \& editing (supporting).
\textbf{J. A. Frenje}: Conceptualization (equal); Funding acquisition (equal); Project administration (equal); Supervision (lead); Writing – review \& editing (supporting).

\section*{Data availability}
The data that support the findings of this study are available from the corresponding author upon reasonable request.

% REVTeX selects the AIP bibliography style automatically.
% Keep all \cite{...} keys in your body unchanged.
\bibliography{references}

\end{document}